%% file: main.tex
\documentclass[aps,prl,reprint,superscriptaddress,amsmath,amssymb,longbibliography]{revtex4-2}
\usepackage{graphicx}
\usepackage[hidelinks]{hyperref}
\input{frontmatter}
\hypersetup{pdftitle={\lettertitle},pdfauthor={\letternames}}
\newcommand{\avtau}{\overline{\tau}}
\begin{document}
\title{\lettertitle}
\letterauthors
\begin{abstract}
On an array of weakly coupled Ising squares, exchanging two bond signs can remove frustration from two squares at fixed bond histogram. We prove that a single unfrustrated square slows checkerboard relaxation by a factor of order $e^{4K}$, where $K$ is the internal bond strength. The spatial mean of the single-spin integrated autocorrelation times grows as $1+f e^{4K}$ when a fraction $f$ of the squares are unfrustrated. These squares form the unique smallest set on which adding four-spin heat baths removes the barrier. We test the coverage rule on up to $1024^2$ spins.
\end{abstract}
\maketitle

In our checkerboard Ising simulations, the total energy can appear decorrelated after a few sweeps while a single spin has a correlation time of several thousand sweeps. To trace this disparity to specific bonds, we use the parallel color updates of sparse Ising machines~\cite{aadit2022massively,nikhar2024all} on a lattice of weakly coupled $2\times2$ squares. Exchanging two bond signs changes which squares are frustrated at fixed bond histogram.

Rare unfrustrated clusters can produce a long tail in spin-glass relaxation~\cite{randeria1985low}, and related bounds describe equilibration in the Griffiths phase~\cite{alexander1998convergence}. Spatial averages of spin autocorrelations in bond-diluted magnets~\cite{takano1989relaxation} and distributions of local flipping times in spin glasses~\cite{roma2006signature} probe different aspects of such heterogeneous dynamics. The sensitivity to bond placement also appears in ground-state studies, where plaquette constructions tune the difficulty of a search~\cite{perera2020computational} and a single bond perturbation can rearrange spins over a large region~\cite{shen2024universal}. Here each strong square has a fixed size. We can vary the cost of a local reversal independently of the fraction of sites on which it occurs.

In a ground configuration of an isolated frustrated square, flipping an endpoint of the unsatisfied bond moves the mismatch to the next edge at no cost. On an unfrustrated square, the first flip out of either ground configuration breaks two satisfied bonds and costs $4K$ in internal energy. Once the squares interact, nearby spins can inherit the slow orientation. We show that the array retains the single-square relaxation scale and bound how much of that slow motion reaches a spin chosen uniformly from the lattice.

\textit{Model and observables.---}We partition an even square torus of $N=L^2$ Ising spins $\sigma_x=\pm1$, $L\ge4$, into $M=N/4$ disjoint $2\times2$ squares, which we call tiles. At zero field the dimensionless Hamiltonian is
\begin{equation}
 \beta H=-K\sum_{\langle ij\rangle_{\rm in}}s_{ij}\sigma_i\sigma_j
          -\sum_{\langle ij\rangle_{\rm out}}w_{ij}\sigma_i\sigma_j .
 \label{eq:H}
\end{equation}
The four internal bonds on each tile have magnitude $K\ge0$. Their sign product is $+1$ for an even number of negative bonds (unfrustrated) and $-1$ for an odd number (frustrated)~\cite{vannimenus1977theory}. We label tiles by this parity and write $f=r/M$ when $r$ tiles are even. We allow either sign on the remaining nearest-neighbor bonds, with $|w_{ij}|\le w$, and take $K$ large at fixed $w$ satisfying $4\tanh(2w)<1$.

A sweep draws black spins given white, then white given the new black spins. Its nonzero eigenvalues are those of the positive semidefinite operator $S=PQP$, where $P,Q$ project in $L^2(\pi)$ onto black- and white-spin functions, respectively. We define $g$ as one minus the largest eigenvalue on centered functions. The equilibrium single-spin integrated autocorrelation time (IAT) in sweeps and its spatial mean are
\begin{equation}
 \tau_x=1+2\sum_{t\ge1}\langle\sigma_x(0)\sigma_x(t)\rangle_\pi,
 \qquad \avtau=\frac{1}{N}\sum_x\tau_x .
 \label{eq:tau}
\end{equation}
Spin-flip symmetry gives each spin mean zero and variance one, so its sample mean over $n$ sweeps has asymptotic variance $\tau_x/n$. The mean $\avtau$ averages this cost over sites, whereas magnetization also samples correlations between sites.

\textit{Theorem 1 (relaxation at fixed layout).---}For every allowed array,
\begin{align}
 g^{-1}&\asymp_w
 \begin{cases}
  1,&r=0,\\ e^{4K},&r\ge1,
 \end{cases}
 &\avtau&\asymp_w 1+f e^{4K}.
 \label{eq:laws}
\end{align}
We write $A\asymp_w B$ when $A/B$ lies between positive constants depending only on $w$, uniformly in $L$, $K$, $r$, and layout. Each even-tile spin has $\tau_x\asymp_w e^{4K}$. The inverse-gap law also holds in continuous time at unit update rate per site. We verified Theorem~1 and its three corollaries with Lean~4 (Sec.~S5 in Ref.~\cite{supp}).

\begin{figure*}[t]
\centering\includegraphics[width=.94\textwidth]{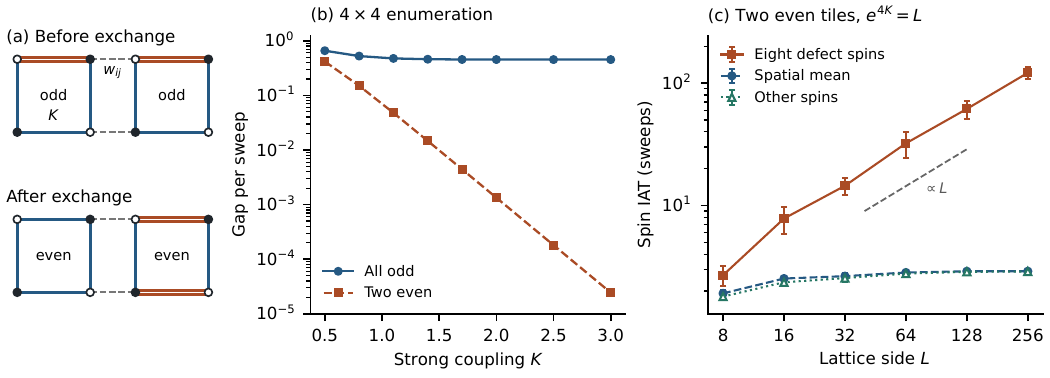}
\caption{\label{fig:separation}Exchanging two bond signs. (a) Filled and open sites are the two checkerboard sublattices. A red double line denotes a negative internal bond and a blue line a positive one, both of magnitude $K$. Dashed bonds have couplings $w_{ij}$. (b) Full-state enumeration on a $4\times4$ torus at $w=0.04$. (c) Along $e^{4K}=L$, the eight even-tile spins carry weight $8/L^2$ in the spatial mean. The short dashed segment marks unit slope on logarithmic axes. Bars give pointwise 95\% Student intervals across eight independent CPU chains with 1024-sweep batches.}
\end{figure*}

\textit{Corollary 1 (fixed bond histogram).---}Suppose each tile starts with one negative bond. Exchanging a negative bond on one tile with a positive bond on another leaves them with zero and two negative bonds, respectively. The histogram and all external couplings are fixed by this exchange. By Eq.~\eqref{eq:laws} the inverse gap grows from order one to order $e^{4K}$. On a $4\times4$ torus at $K=3$ and $w=0.04$, full enumeration gives sweep gaps of $0.45139$ before the exchange and $2.4560\times10^{-5}$ after it (Fig.~\ref{fig:separation}(b)).

\begin{figure}[htb]
\centering\includegraphics[width=.94\columnwidth]{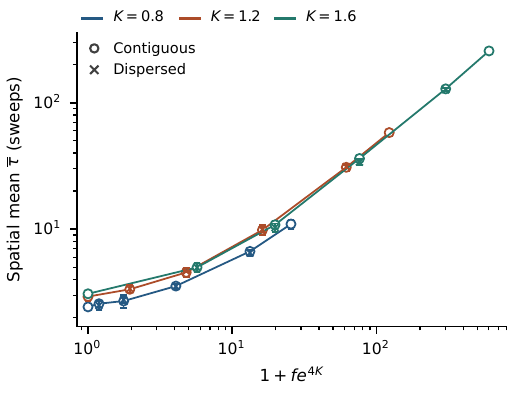}
\caption{\label{fig:crossover}Spatial mean spin IAT at $L=32$, $w=0.04$, against the scale in Eq.~\eqref{eq:laws}. At $f=0$ the means are 2.42, 2.92, and 3.08 in order of increasing $K$. Circles mark contiguous layouts, crosses dispersed layouts. At $f=0,1$ the layout is unique. Bars give pointwise 95\% Student intervals across six independent chains per condition (1024-sweep batches).}
\end{figure}

\textit{Corollary 2 (sampling crossover).---}The slow spins contribute an order-one correction to $\avtau$ when $f e^{4K}\asymp1$. With just two even tiles, this leaves a window $1\ll e^{4K}\ll M$ in which their spins take exponentially many sweeps to decorrelate and a uniformly chosen site still has bounded mean sampling cost. Along the path $e^{4K}=L$ in Fig.~\ref{fig:separation}(c), the eight even-tile spins at $L=256$ had a mean correlation time of $121\pm13$ sweeps, against a spatial mean of $2.90\pm0.14$. At $L=32$ and $w=0.04$, plotting $\avtau$ against $1+f e^{4K}$ brings the three coupling series onto a common scale (Fig.~\ref{fig:crossover}). Grouping or dispersing the even tiles gave similar IATs over the measured range. In both layouts the fractions bracketing a doubling of the all-odd mean fell from $[1/8,1/2]$ at $K=0.8$ to $[1/128,1/32]$ at $K=1.6$ (Fig.~S1 in Ref.~\cite{supp}).

\textit{Origin of the two laws.---}On an isolated tile the sign product determines what one color remembers about the other. Write $a=\tanh(2K)$ and choose a spin gauge $\sigma_i\mapsto\epsilon_i\sigma_i$, $\epsilon_i=\pm1$. Given black spins $b_1,b_2$, both white spins on an even tile have conditional mean $a(b_1+b_2)/2$. Their symmetric combination therefore passes between colors with amplitude $a$. On an odd tile the second mean becomes $a(b_1-b_2)/2$ and the two orthogonal combinations each pass with amplitude $a/\sqrt2$. These amplitudes give the largest correlation $c=\|PQ\|$ on centered functions (Sec.~S1 in Ref.~\cite{supp}).

For single-site heat baths $E_i$ at unit rate, the positive generator $H_{\rm s}=\sum_i(I-E_i)$ satisfies $H_{\rm s}\ge(I-P)+(I-Q)$ because updates of the same color commute. The operator on the right has lowest centered eigenvalue $1-c$, and a linear combination of spins attains that bound for $H_{\rm s}$ on either tile. The isolated gaps are
\begin{equation}
 d_{\rm e}=1-a,\qquad d_{\rm o}=1-a/\sqrt2 .
 \label{eq:local}
\end{equation}
Following one spin through both colors gives its normalized autocorrelation at lag $t\ge1$. With $z=a^2$, we find
\begin{equation}
 C_{\rm o}(t)=(z/2)^t,\qquad C_{\rm e}(t)=\frac{z^t}{2-z}.
 \label{eq:lags}
\end{equation}
Even at large $K$, a spin on an odd tile loses at least half its correlation per sweep. On an even tile the fraction $1/(2-z)$ of the spin variance carried by the slow mode tends to one as $K$ increases. A single spin then records which of the two ground configurations the tile occupies. Summing the lag correlations gives $\tau_{\rm o}\to3$ and $\tau_{\rm e}\sim e^{4K}/2$. In the uncoupled array $\avtau=\tau_{\rm o}+f(\tau_{\rm e}-\tau_{\rm o})$ exactly, so the fraction needed to double the all-odd mean is $\tau_{\rm o}/(\tau_{\rm e}-\tau_{\rm o})\sim6e^{-4K}$ (Fig.~S1(b) in Ref.~\cite{supp}).

\begin{figure*}[t]
\centering\includegraphics[width=.94\textwidth]{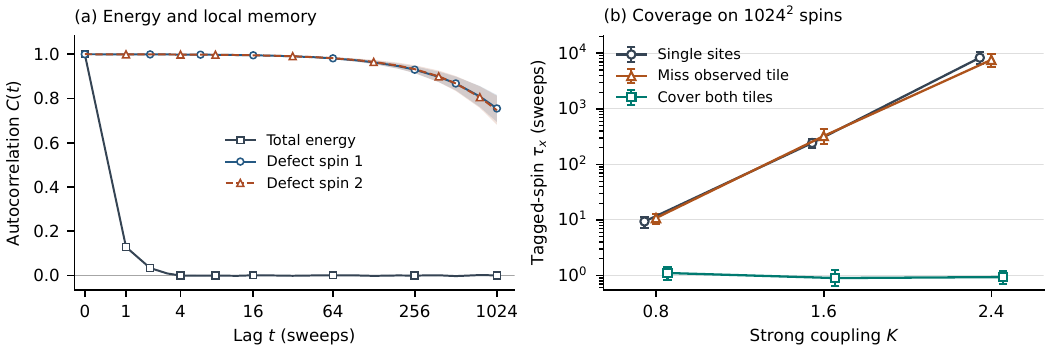}
\caption{\label{fig:coverage}Local memory on arrays with two even tiles at $w=0.04$. (a) Energy and tagged-spin correlations from the same eight trajectories at $L=256$, $K=2.4$. Lines connect measured lags, spaced logarithmically in $1+t$. Shading gives pointwise 95\% Student intervals across chains. (b) IAT of a spin on the second even tile at $L=1024$. Both augmented sweeps add two tile draws. One covers both even tiles, the other the first even tile and an odd neighbor. Bars give pointwise 95\% chain-bootstrap intervals. Small horizontal offsets separate the schedules in (b).}
\end{figure*}

Now fix the exterior of tile $v$. Its eight boundary bonds shift the relative log weights of two internal configurations by at most $16w$. The conditional single-site gap is therefore at least $e^{-16w}d_v$, with $d_v$ the isolated gap in Eq.~\eqref{eq:local}.

Let $F_v$ draw all four spins of tile $v$ given its exterior. Changing spins across one interface perturbs this law by at most $\tanh(2w)$ in total variation. The four interfaces give total influence at most $\rho=4\tanh(2w)$, so the tile generator $B=\sum_v(I-F_v)$ has gap at least $1-\rho$~\cite{wu2006poincare}. Comparing its form with the conditional single-site form gives the lower bound below. For the upper bound we test a function of the tile with the smallest $d_v$, which site updates elsewhere leave fixed. The continuous-time single-site gap $\gamma$ satisfies
\begin{equation}
 (1-\rho)e^{-16w}\min_v d_v\ \le\ \gamma\ \le\ e^{16w}\min_v d_v .
 \label{eq:min}
\end{equation}
Since each black site interacts with at most four white sites, a two-layer projection estimate transfers this bound to the sweep gap, $\gamma/(16+\gamma)\le g\le2\gamma$~\cite{qin2024analysis,anshu2016simple,supp}.

How far a slow tile can affect the mean depends on the paths connecting it to other spins. Let $C_{vu}$ bound the change in tile $v$'s conditional law, in total variation, when only $u$ changes. Counting interfaces gives a symmetric matrix with row and column sums at most $\rho$. In $D=\sum_{j\ge0}C^j$, paths from the tile $v_x$ containing spin $x$ to even tiles at distance at least $\ell$ carry total weight at most $\rho^\ell/(1-\rho)$.

For a black spin the lag sum gives $\tau_x+1=2\langle\sigma_x,(I-S)^{-1}\sigma_x\rangle_\pi$ on centered functions, with colors interchanged for a white spin. To bound this form, solve $Bu=\sigma_x$. Changing tile $v$ changes $u$ by at most $2D_{v_xv}$. The variational formula tests $\sigma_x=\sum_v(I-F_v)u$ against centered functions of spins on the same sublattice as $x$. Each tile contributes at most $2e^{8w}D_{v_xv}/\sqrt{d_v}$ to the bound on $\sqrt{\tau_x+1}$ [Eq.~(S1) and Sec.~S3 in Ref.~\cite{supp}]. Cauchy--Schwarz bounds the square using one row sum of $D$, and averaging over $x$ introduces one column sum. Each is at most $(1-\rho)^{-1}$, giving
\begin{equation}
 \avtau+1\le\frac{4e^{16w}}{(1-\rho)^2}
 \left(\frac{1-f}{d_{\rm o}}+\frac{f}{d_{\rm e}}\right).
 \label{eq:avg}
\end{equation}
A single even tile sets the relaxation scale of the whole array, yet its contribution to the bound on $\avtau$ is $O_w(e^{4K}/M)$ even after summing its influence over other spins. The $r$ even tiles together contribute $O_w(f e^{4K})$, with $f=r/M$. For the lower bound, use each of the $4r$ even-tile spins as a trial function. Its mean conditional variance under a site draw is $O_w(e^{-4K})$, so its IAT is at least of order $e^{4K}$.

\textit{Corollary 3 (minimal refresh set).---}Cluster samplers for frustrated Ising systems can use a plaquette decomposition~\cite{kandel1992cluster} or exchange a cluster between replicas at fixed total energy~\cite{zhu2015efficient}. We retain every site heat bath and add four-spin draws on a set $A$ of tiles. Each move runs at unit rate in continuous time. An ordered pass $T$ makes each draw once given its current exterior, with $g_{\rm rev}=1-\|T\|^2$ the gap of $T^*T$ on centered functions. The even tiles form the unique smallest $A$ for which the continuous-time gap and $g_{\rm rev}$ are bounded below by a positive constant depending only on $w$. Omitting any even tile makes both gaps $O_w(e^{-4K})$ in every fixed order.

A joint draw can reverse an even tile with all internal bonds satisfied, while site draws control the conditional variance on odd tiles. A spin on a missed even tile changes only at its own site draw, whose small conditional variance bounds both gaps from above. With full coverage, $\|T^n\|\le\|T\|^n=(1-g_{\rm rev})^{n/2}$ bounds the absolute lag-$n$ correlation of every centered, unit-variance observable uniformly. With partial coverage, this gap estimate leaves the IAT of a particular observable undetermined.

\textit{Sampling tests.---}Under site updates ($L=256$, $K=2.4$, $w=0.04$), the total energy autocorrelation fell from $0.129$ at lag one to $0.034$ at lag two. By lag four it was consistent with zero while both tagged-spin correlations remained above $0.998$ (Fig.~\ref{fig:coverage}(a)). We tracked the product $\sigma_{x_1}\sigma_{x_2}$ of spins tagged on distinct even tiles because it shares the energy's even parity under global spin reversal. At $w=0$, reversing either tile flips the product and preserves the energy and Gibbs law, so the two observables are orthogonal. Intertile bonds break this separate symmetry. At $w=0.04$ the same trajectories gave lag-1024 correlations of $0.512$ for the product and $0.0007$ for the energy (Sec.~S7 in Ref.~\cite{supp}).

With partial coverage (Corollary~3) the product can miss a slow spin. At $L=512$, refreshing one even tile cut the product IAT from about 3900 sweeps to one, while the missed spin still took about 6800 sweeps on the same trajectories. At $L=1024$, redirecting one of two draws from an odd neighbor to the missed tile cut its tagged IAT from about 7600 sweeps to one (Fig.~\ref{fig:coverage}(b)).

With defect coordinates withheld, the product of the four bond signs identified both defects on all eight $L=256$ layouts ($K=2.4$, $w=0.04$). Including search time, targeting gave $3.0\times10^3$--$5.1\times10^3$ times the single-site effective-sample rate over 16 tags (Fig.~S2(a) in Ref.~\cite{supp}). At $L=512$ the gains were $3.5\times10^3$--$4.9\times10^3$ for 1024 or 3072 even tiles ($f=1/64,3/64$, Fig.~S2(c) in Ref.~\cite{supp}).

At $L=512$, $r=2$, targeting and two-color all-tile updates gave tagged IATs near one sweep (Table~S3 in Ref.~\cite{supp}). Targeting cut four-spin draws per effective tagged sample from about $7.0\times10^4$ to $2.1$ ($3.3\times10^4$-fold) and retained all $L^2$ site draws. One joint draw per tile gave $1.35$ times the targeted throughput on the V100.

\textit{Discussion.---}The sign exchange separates a plaquette's reversal time from its weight in the spatial mean. For a p-bit sampler~\cite{aadit2022massively,nikhar2024all} with additive costs $c_{\rm s},c_{\rm b}$ per site and tile draw, the equal-IAT threshold $c_{\rm b}/c_{\rm s}=4/(1-f)$ tends to the number of spins per tile as $f\to0$. Across two tags and three densities, targeting costs less above ratios of 3.92--4.56 calculated from the measured IATs (Eq.~(S16) in Ref.~\cite{supp}).

At $K=2.4$ we varied the intertile coupling and the field separately. The zero-field bound requires $w<\tfrac12\operatorname{arctanh}(1/4)\simeq0.1277$. At $w=0.18$, refreshing both adjacent even tiles on $256^2$ spins gave tagged IATs of 2.87 and 2.92 sweeps (Fig.~S2(b) in Ref.~\cite{supp}). With $w=0.04$ we enumerated a $4\times4$ torus for three random field patterns up to $h_{\max}=0.2$. At that amplitude, targeting cut the centered tagged IATs from 6363--7371 sweeps to 1.03--1.04 (Sec.~S7 in Ref.~\cite{supp}). Both tests used disjoint tiles. When strong plaquettes share an edge, reversing one flips two spins of its neighbor, and whether single-plaquette updates suffice remains open.

\begin{acknowledgments}
\textit{Acknowledgments.---}OpenAI Codex was used to explore preliminary research directions, and Google Gemini suggested additional numerical controls. We proved the theoretical results and carried out the simulations.
\end{acknowledgments}

\textit{Data availability.---}Supporting numerical data are included in the Supplemental Material~\cite{supp}; the simulation code and Lean proofs are available in Ref.~\cite{repo}.
\bibliography{references}
\end{document}


\title{Supplemental Material for \textquotedblleft\lettertitle\textquotedblright}
\letterauthors
\maketitle

\section*{S1. Color projections and the single-tile spectrum}
Let $P$ and $Q$ denote conditional expectation onto the black and white spins in the finite equilibrium space $L^2(\pi)$. We take all norms on the subspace orthogonal to constants unless specified otherwise. The two conditional expectations are orthogonal projections. A full sweep on observables is their product, with the order set by the color updated first. Its nonzero eigenvalues are those of $S=PQP$ restricted to the range of $P$. Indeed, the two products $PQ$ and $QP$ have identical nonzero spectra and the image of $PQ$ lies in $\operatorname{ran}P$. The finite Gibbs law has full support. Each sweep can take any configuration to any other with positive probability, so $c=\|PQ\|<1$ on centered functions and $g=1-c^2$. For a black spin $h=\sigma_x$, its autocorrelation after $t$ sweeps is $\ip{h}{S^t h}$. The white marginal obeys the same formula with $P,Q$ interchanged. Summing the convergent series gives
\begin{equation}
 \tau_x+1=2\ip{h}{(I-S)^{-1}h}
 =2\sup_{k\in\operatorname{ran} P,\ k\perp1,\ k\ne0}
 \frac{|\ip{h}{k}|^2}{\ip{k}{(I-S)k}} .
 \label{eq:var}
\end{equation}
Positivity of $S$ gives $\tau_x\ge1$ for the single-site checkerboard chain.

Write $A=(A_1,A_2)$ and $B=(B_1,B_2)$ for the spins of the two colors on an isolated tile. A spin gauge changes individual spin signs and preserves all single-spin autocorrelations. In units of $K$, the internal coupling matrix is gauge-equivalent to
\begin{equation}
 J_{\rm e}=\begin{pmatrix}1&1\\1&1\end{pmatrix},
 \qquad J_{\rm o}=\begin{pmatrix}1&1\\1&-1\end{pmatrix}.
\end{equation}
Put $a=\tanh(2K)$ and $z=a^2$. On the odd tile, conditioning on $A$ sends $B_1$ and $B_2$ to $a(A_1+A_2)/2$ and $a(A_1-A_2)/2$, respectively. These two functions are orthogonal under the uniform color marginal, and their product vanishes for every $A$. Since $B_1$ and $B_2$ are conditionally independent given $A$, the conditional mean of $B_1B_2$ vanishes as well. The three singular values on centered functions are therefore $a/\sqrt2,a/\sqrt2,0$.

On the even tile both conditional means equal $a(A_1+A_2)/2$, so one color update sends the spin difference to zero and the spin sum to $a(A_1+A_2)$. Conditional independence now gives $\E[B_1B_2\mid A]=z(1+A_1A_2)/2$. Taking the equilibrium mean gives the pair moment $z/(2-z)$ on either color. Subtracting this moment shows that the centered product has eigenvalue $z/2$ under color exchange. Following a single spin through $t\ge1$ full sweeps gives
\begin{equation}
 C_{\rm o}(t)=(z/2)^t,\qquad C_{\rm e}(t)=z^t/(2-z).
\end{equation}
For example, on the even tile the symmetric component carries the fraction $1/(2-z)$ of a single spin's variance. With all external couplings zero the tile trajectories are independent. Tensor products give the sweep gap and averaging the two geometric series gives
\begin{equation}
 g=\begin{cases}1-z/2,&r=0,\\1-z,&r>0,\end{cases}
 \qquad \overline{\tau}=\frac{2+z}{2-z}+
                  \frac{2fz^2}{(2-z)(1-z)} .
 \label{eq:product}
\end{equation}

For the continuous-time dynamics, let $E_i$ be the heat bath at site $i$ and $Q_i=I-E_i$. Its positive generator is $H_{\rm s}=\sum_i Q_i$ (the Markov semigroup is $e^{-tH_{\rm s}}$). The updates of one color commute, so the sum of their complements dominates the complement of their product. Thus $H_{\rm s}\ge(I-P)+(I-Q)$. On a principal-angle plane the latter has eigenvalues $1\pm c_j$, where $c_j$ is a singular value of the map between the two color spaces. An unpaired direction gives an eigenvalue at least one. The global lower bound $1-c$ follows. On one tile it is attained on the linear-spin subspace. In that subspace the generator is the identity minus $a/2$ times the signed bipartite adjacency matrix. The top adjacency eigenvalues on even and odd tiles are $2$ and $\sqrt2$, respectively. This proves the isolated continuous-time gaps $d_{\rm e}=1-a$, $d_{\rm o}=1-a/\sqrt2$ used in the Letter.

\section*{S2. Transferring the tile estimates to the connected array}
Write $F_v$ for the joint heat bath on tile $v$ and $H_v=\sum_{i\in v}Q_i$. Given the exterior, the eight boundary bonds tilt the isolated tile law by a weight whose logarithm has range at most $16w$. For two probability laws with density ratio in $[b,B_0]$, compare the conditional variances through the infimum of $\E[(u-k)^2]$ over all $k$ independent of the updated site. The same formula over constants applies to the variance of $u$. The ratio of the resulting gaps lies in $[b/B_0,B_0/b]$. On each exterior fiber we obtain
\begin{equation}
 H_v\ge\delta_v(I-F_v),\qquad \delta_v=e^{-16w}d_v .
 \label{eq:fiber}
\end{equation}
The unconditional marginal on tile $v$ has the same oscillation bound on its relative log density. To see this, compare the exterior partition sums at two internal configurations term by term. For a test function supported on $v$, conditioning on all exterior spins can only reduce each single-site Dirichlet term compared with the corresponding marginal Dirichlet term. Testing with an isolated eigenfunction and using the variance comparison gives $\gap H_{\rm s}\le e^{16w}\min_v d_v$.

Set $B=\sum_v(I-F_v)$. For tiles $v,u$ let $C_{vu}$ be a symmetric upper bound on the change, in total variation, of the conditional law at $v$ when the spins in $u$ change. Per interface there are two bonds. The change in conditional log weight has oscillation at most $8w$. For two normalized laws $p,q$, an oscillation $b$ of $\log(p/q)$ bounds their total variation by $\tanh(b/4)$. Indeed, for a density ratio in $[m,M']$ of mean one its positive deviation has mean at most $(1-m)(M'-1)/(M'-m)$, whose maximum at fixed $M'/m=e^b$ occurs at $M'=1/m$. Counting repeated interfaces separately on the $4\times4$ torus gives row and column sums at most $\rho=4\tanh(2w)$.

For a function $u$ write $\osc_v u$ for its largest variation when only tile $v$ changes. Couple two heat-bath draws maximally at the updated tile. If the updated tile is $u\ne v$, the new oscillation over tile $v$ is bounded by the old oscillation at $v$ plus $C_{uv}$ times that at $u$. A draw at $v$ removes its own oscillation. The vector of oscillations, as a row, therefore propagates under $I-B/M$ with entrywise upper bound $I-(I-C)/M$. Its sum contracts by $1-(1-\rho)/M$. Apply the bound to an eigenfunction for the smallest nonzero eigenvalue of $B$. For the inverse, sum the geometric series on centered functions. With $D=(I-C)^{-1}$ one obtains
\begin{equation}
 \gap B\ge1-\rho,\qquad \osc_v(B^{-1}h)\le\sum_u(\osc_u h)D_{uv}.
 \label{eq:osc}
\end{equation}
In particular, $\gamma=\gap H_{\rm s}$ satisfies
\begin{equation}
 (1-\rho)e^{-16w}\min_v d_v\le\gamma\le e^{16w}\min_v d_v .
 \label{eq:cont}
\end{equation}

To compare $\gamma$ with $g$, first use $1-c\le\gamma$ from Sec.~S1. For the other direction, apply the two layers of site projections to a centered function $\psi$. Call the output $\eta$. The residual $Q_i$ at a first-layer site is zero just after that layer. Subsequent commuting projections contract its norm. A noncommuting update $E_j$ can increase the residual norm by at most $\|Q_j\psi_{j-1}\|$, where $\psi_{j-1}$ is the input to that update. Each site has at most four neighbors. Cauchy--Schwarz, followed by summation over first-layer sites, gives $\sum_i\|Q_i\eta\|^2\le16(\|\psi\|^2-\|\eta\|^2)$. Second-layer residuals vanish and the squared update losses telescope. Since $\gamma\|\eta\|^2\le\sum_i\|Q_i\eta\|^2$, we have
\begin{equation}
 \frac{\gamma}{16+\gamma}\le g\le2\gamma .
\end{equation}
Now $d_{\rm o}\ge1-1/\sqrt2$ and $d_{\rm e}=2/(1+e^{4K})$. These estimates prove the worst-mode part of Theorem 1.

\section*{S3. Local and spatially averaged spin correlation times}
For $h=\sigma_x$, let $u=B^{-1}h$. Equation~\eqref{eq:osc} gives $\osc_v u\le2D_{v_xv}$. On each exterior fiber solve $H_v b_v=(I-F_v)u$ with zero conditional mean. The energy of this solution obeys
\begin{equation}
 \sum_{i\in v}\|Q_i b_v\|^2
 \le \delta_v^{-1}\|(I-F_v)u\|^2
 \le (\osc_v u)^2/(4\delta_v).
\end{equation}
The last inequality bounds the variance of a variable by one quarter of its squared range. For centered $k$ on the color of $x$, $\ip{h}{k}=\sum_{v,i\in v}\ip{Q_i b_v}{k}$. The two sites on the opposite color give zero. For the other two, $Q_i$ kills every function of the opposite color, so the pairing is unchanged if we replace $k$ with $(I-Q)k$. Here $Q$ projects onto that opposite color. Cauchy--Schwarz on the two sites of each tile yields
\begin{equation}
 |\ip{h}{k}|\le\sqrt{2}\sum_v D_{v_xv}\delta_v^{-1/2}
       \sqrt{\ip{k}{(I-S)k}} .
\end{equation}
Taking the supremum in Eq.~\eqref{eq:var} first bounds each $\tau_x+1$ by $4(\sum_v D_{v_xv}\delta_v^{-1/2})^2$. Both sums of $D$ are bounded by $(1-\rho)^{-1}$ in the respective row and column directions. Apply weighted Cauchy--Schwarz along each row, then sum down the columns. Since each tile has four sites, the average is
\begin{equation}
 \overline{\tau}+1\le\frac{4e^{16w}}{(1-\rho)^2}
       \left[\frac{1-f}{d_{\rm o}}+\frac{f}{d_{\rm e}}\right].
\end{equation}
This step also gives an upper bound of order $e^{4K}$ at any individual site. In the walk expansion $D=\sum_{j\ge0}C^j$, a site at tile distance $\ell$ from the nearest even tile receives at most $\rho^\ell/(1-\rho)$ total row mass from even tiles.

For the lower bound choose $k=h$ in Eq.~\eqref{eq:var}. Conditional independence within one color gives $\ip{h}{(I-S)h}=\E[\Var(\sigma_x\mid\sigma_{\ne x})]$. At an even tile, conditioning on the exterior and comparing the tile marginal with the isolated law bounds this number by $e^{16w}\,2(1-z)/(2-z)$. The isolated value follows by averaging $1-\tanh^2[K(A_1+A_2)]$ in the even-tile marginal. Since each $\tau_x\ge1$,
\begin{equation}
 \overline{\tau}+1\ge 2(1-f)+
    f\max\left\{2,e^{-16w}\frac{2-z}{1-z}\right\}.
\end{equation}
Now $(1-z)^{-1}=\cosh^2(2K)$. This gives the even-site and spatial-mean estimates. Exchanging two signs on distinct odd tiles with one negative bond each gives $r=2$ and $f=2/M$. For the crossover use $\max(1,x)\le1+x\le2\max(1,x)$ at $x=f e^{4K}$. These substitutions prove Corollaries 1 and 2.

\section*{S4. Sufficiency and necessity of covering all even tiles}
The continuous-time form for a selected set $A$ is $H_A=H_{\rm s}+\sum_{v\in A}(I-F_v)$. Write $c_w=(1-\rho)e^{-16w}/1024$. The isolated odd-tile gap satisfies $d_{\rm o}\ge1-1/\sqrt2$. We use $1/1024$ here to match the bound obtained in Lean from paths of single-spin flips (Sec.~S5). Equation~\eqref{eq:fiber} then gives $H_v\ge e^{-16w}(I-F_v)/1024$ on each odd tile. A selected even tile contributes $I-F_v$ directly. If all even tiles belong to $A$, Eq.~\eqref{eq:osc} yields $\gamma_A=\gap H_A\ge c_w$. Testing with one unit-variance spin yields $\gamma_A\le2$ because only its own site and its own tile can change that observable.

For a deterministic pass write $R_j$ for its conditional projections in order of application. Let $y_0=h$, $y_j=R_j y_{j-1}$ and $y=y_{\rm final}$. After its own update the residual of constraint $i$ is zero. A later noncommuting projection can increase its norm by at most $\|y_j-y_{j-1}\|$. There are at most five moves per tile. Only moves on the same tile or on one of its four neighbors can fail to commute. At greater separation the two conditional laws factor given the other spins. Hence each move has at most 25 potential noncommuting partners, with the same bound for rows and columns of the incidence matrix. Summing squared residuals gives
\begin{equation}
 c_w\|y\|^2\le\sum_j\|(I-R_j)y\|^2
        \le 25^2\sum_j\|y_j-y_{j-1}\|^2
        =625(\|h\|^2-\|y\|^2).
\end{equation}
Thus $g_{\rm rev}=\gap(T^*T)=1-\|T\|^2\ge c_w/(625+c_w)$ for every ordering. Reversing the order interchanges $T^*T$ and $TT^*$, which have the same gap. For a centered observable $h$ of unit variance, the forward chain therefore obeys $|\ip{h}{T^n h}|\le\|T\|^n=(1-g_{\rm rev})^{n/2}$ at lag $n$.

For the converse let $h=\sigma_x$ lie on an omitted even tile. All projections except $E_x$ fix $h$. Moving the projections on one side of $E_x$ across the inner product gives $\ip{h}{Th}=\ip{h}{E_xh}$. The even-site form in Sec.~S3 bounds $\|(I-E_x)h\|^2$ by $64e^{16w-4K}$. The formal proof gives the same upper bound. Hence
\begin{equation}
 \gamma_A\le64e^{16w-4K},\qquad
 g_{\rm rev}\le1-\|Th\|^2\le2(1-\ip{h}{Th})\le128e^{16w-4K}.
\end{equation}

\input{supplement-methods}

%% file: frontmatter.tex
\newcommand{\lettertitle}{A single unfrustrated plaquette can slow checkerboard Ising dynamics exponentially}
\newcommand{\letternames}{Qimin Zhang, Hao Tan, Yinsheng Liao}
\newcommand{\letterauthors}{%
  \author{Qimin Zhang}
  \affiliation{The Hong Kong Polytechnic University, Hong Kong, China}
  \author{Hao Tan}
  \email[Corresponding author: ]{tanhao4869@gmail.com}
  \affiliation{The Hong Kong University of Science and Technology (Guangzhou), Guangzhou, China}
  \author{Yinsheng Liao}
  \affiliation{Nanyang Technological University, Singapore}}

%% file: supplement-methods.tex
\section*{S5. Finite-state enumeration and formal verification}
For the $4\times4$ torus we enumerate all 65\,536 spin configurations. Let $p(a,b)$ be their joint Gibbs table in the two color coordinates, each of which has 256 states. The matrix $U_{ab}=p(a,b)/\sqrt{p_A(a)p_B(b)}$ represents conditional expectation in Euclidean coordinates. The checkerboard gap is one minus the square of its second singular value. On the black color let $S_A=UU^\top$, $s_a=\sqrt{p_A(a)}$, and $h_a=s_a\sigma_x(a)$. Then $\tau_x=2h^\top(I-S_A+ss^\top)^{-1}h-1$. For white sites we use $U^\top U$. We vary $K$ from $0.5$ to $3$ and use $w=0,0.04,0.10$. At $w=0$ both layouts agree with Eq.~\eqref{eq:product} within $5.5\times10^{-15}$ in the gap and $2.1\times10^{-10}$ relative error in $\overline{\tau}$.

With added tile draws we represent each conditional expectation on the same Gibbs space, multiply the projections in the specified order, and diagonalize the forward-and-reverse product. Table~\ref{tab:enum} compares equal numbers of extra draws. We also solve the forward Poisson equation to compute the stationary correlation time at a site on the second even tile. A draw on the first even tile and a second draw on an adjacent odd tile give $\tau_x=7385.28$, compared with $1.042$ when both even tiles receive a draw. The four-spin update has a 16-state conditional Gibbs distribution under either placement.

\begin{table}[h]
\caption{\label{tab:enum}Complete-state calculation at $L=4$, $K=2.4$, $w=0.04$. Each augmented sweep visits black sites, white sites, then its two specified tiles. The continuous-time column uses unit rates.}
\begin{ruledtabular}
\begin{tabular}{lrr}
Tiles added & $\gamma_A$ & $\gap(T^*T)$\\
\hline
None & $1.35421\times10^{-4}$ & $2.70698\times10^{-4}$\\
Both even & $0.272497$ & $0.471440$\\
One even and one odd & $1.35421\times10^{-4}$ & $2.70699\times10^{-4}$\\
Two odd & $1.35493\times10^{-4}$ & $2.71099\times10^{-4}$\\
\end{tabular}
\end{ruledtabular}
\end{table}

We checked the explicit single-site gap and mean-IAT bounds on 45 additional signed arrays at $L=4$, with $r=0,\ldots,4$ and bounds on the weak couplings up to $0.125$. A sparse diagonalization of the continuous-time generator covered 12 parameter and layout pairs. Enumeration also gives the IAT of the total energy. At $K=3$, $w=0.04$ the spatial mean spin IAT changes from $3.035$ to $40\,879$ after the bond exchange. The IAT of the total energy changes from $1.741$ to $2.542$.

We diagonalized the single-tile generator for all 16 bond-sign patterns at six values of $K$. As a separate check at $w=0$, the independent-tile formulas give the tagged and spatial-mean IATs for each of the three update schedules at $L=256,512,1024$. These 27 analytic controls are tabulated in the source data.

The accompanying Lean~4.36.0 development starts from a finite Gibbs law with specified bonds and conditional updates. It proves the two-sided relaxation laws, convergence of the stationary spin series, the zero-external-coupling formulas, and the three corollaries. For the connected array the formal proof uses paths of up to four spin flips to control a tile gap. Its numerical comparison constants are looser than the isolated-spectrum constants in Sec.~S2. The file \texttt{Audit.lean} records the transitive axiom dependencies of ten public statements. They lie in the set \texttt{propext}, \texttt{Classical.choice}, and \texttt{Quot.sound}. The package includes the source modules, pinned mathlib manifest, and kernel replay entry point.

\section*{S6. Monte Carlo estimators and calibration}
We define one single-site sweep as a black layer followed by a white layer. At each site the heat bath draws $+1$ with probability $(1+\exp[-2h_{\rm loc}])^{-1}$, where $h_{\rm loc}$ is its instantaneous signed local field. Added tile draws follow the white layer. On the fixed two-defect array their order is the first even tile followed by the second selected tile. A GPU step uses integer thresholds on a $2^{53}$-point uniform grid for both site and tile draws. For the tiled GPU implementation the eight exterior spins index the conditional cumulative distribution. Disjoint tiles of the same tile-graph color can update together when the tile torus is bipartite. The second color sees the first color's new state.

For $m$ nonoverlapping batches of $b$ sweeps, let $Y_j$ be the sum of one tagged spin over batch $j$. Our estimator of $\tau_x$ is $\widehat\tau_x=\operatorname{Var}_{j}(Y_j)/b$, with the usual $m-1$ sample-variance denominator. At zero field the stationary spin variance is one. For an observable of unknown variance, such as the product of two spins, we divide by its empirical variance. With $n=mb$ retained sweeps and stationary normalized autocorrelation $C(t)$, the expectation for a unit-variance observable is
\begin{equation}
 \E\widehat\tau_x=\frac{m\tau_b-\tau_n}{m-1},\qquad
 \tau_b=1+2\sum_{t=1}^{b-1}(1-t/b)C(t).
\end{equation}
Short batches can underestimate a long correlation time. We report the batch width with each measurement. For example, in the equal-budget case that misses the observed tile at $L=4$, $K=2.4$ and $w=0.04$, $m=16$ and $b=1024$ give $\E\widehat\tau_x=615$ for the spin with $\tau_x=7385$. Increasing $b$ to 131\,072 at fixed $m=16$ brings the expected estimate within 5\% of the infinite series for this test.

\begin{figure}[htb]
\centering
\begin{minipage}[t]{.48\linewidth}
\textnormal{(a)}\par\includegraphics[width=\linewidth]{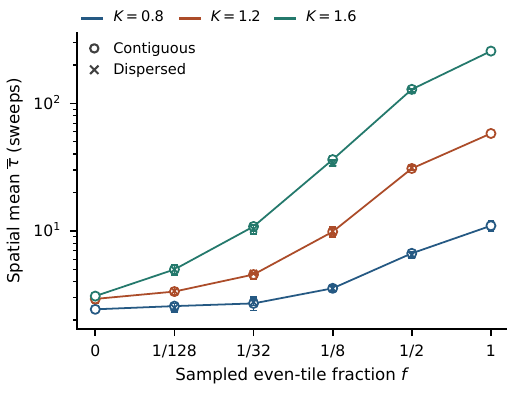}
\end{minipage}\hfill
\begin{minipage}[t]{.48\linewidth}
\textnormal{(b)}\par\includegraphics[width=\linewidth]{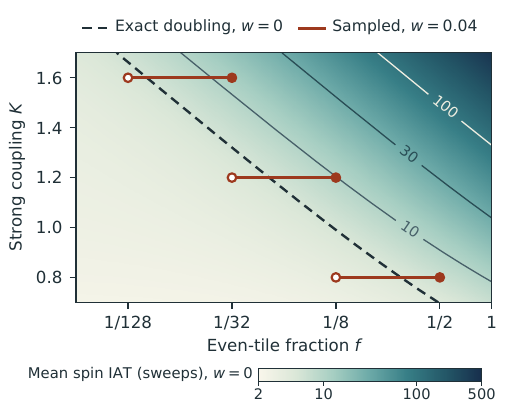}
\end{minipage}
\caption{\label{fig:dens}Density dependence and the doubling of the all-odd mean. (a) The same $32\times32$, $w=0.04$ data as in Fig.~2 of the Letter, at the six sampled fractions (ticks equally spaced). Contiguous sets follow tile row order and dispersed sets a fixed shuffled order. The arrangements share the same signed bond histogram. Bars give pointwise 95\% Student intervals over six chains. (b) Shading gives the exact $\overline{\tau}$ of independent tiles at $w=0$ from Eq.~\eqref{eq:product}. The dashed line marks a doubling relative to the all-odd mean. For $w=0.04$ the open and filled endpoints bracket that doubling between successive sampled fractions. Both layouts gave the same brackets at each $K$.}
\end{figure}

For Fig.~1 of the Letter we used eight independent CPU chains at each $L=8,16,32,64,128,256$ along $e^{4K}=L$. We discarded 2048 sweeps and retained 16\,384 per chain. We tracked all eight even-tile spins and up to 32 background sites sampled without replacement. Their stratum means enter the spatial estimate with weights $8/L^2$ and $1-8/L^2$. The density scan in Fig.~2 of the Letter and Fig.~\ref{fig:dens}(a) sampled up to 32 sites from each nonempty parity class. It used six independent chains for each of 30 parameter and layout choices. A separate CPU size and coupling scan comprised 188 chains. For calibration we compared a further 144 trajectories with enumerated lag-one correlations and finite-batch expectations on $4\times4$ lattices. Over 12 cells the largest deviations were 2.26 and 0.91 estimated standard errors, respectively. The CPU error bars in the figures are between-chain Student intervals.

\section*{S7. GPU tests of the update set and the observable}
We used one NVIDIA Tesla V100-SXM2 (32 GB), JAX and jaxlib 0.10.0, and a separate Threefry random stream for each chain. We checked 768 full-lattice sweeps against a direct evaluation of the Hamiltonian with the same random draws. An independent check used 8192 equilibrium initial states per parameter and update cell to compare lag-one and lag-eight correlations with enumeration. For each combination of $L=256,512,1024$ and $K=0.8,1.6,2.4$, we ran a single-site sweep and two variants that added joint draws on either both even tiles or one even tile and one odd tile. The even tiles were horizontal neighbors, and we tagged the upper-left spin of each. At each size and coupling we ran eight independent chains per schedule for the lengths in Table~\ref{tab:schedule}, four from the all-plus state and four from random configurations.

\begin{table}[h]
\caption{\label{tab:schedule}GPU sweep counts per chain for the first series. Figure~3(b) of the Letter uses the longer batch at each $K$.}
\begin{ruledtabular}
\begin{tabular}{crrr}
$K$ & Discarded & Retained & Batch widths\\
\hline
0.8 & 1024 & 4096 & 128, 256\\
1.6 & 4096 & 65\,536 & 2048, 4096\\
2.4 & 65\,536 & 2\,097\,152 & 65\,536, 131\,072\\
\end{tabular}
\end{ruledtabular}
\end{table}

We average the eight chain estimates at fixed layout. For the first series we draw 20\,000 bootstrap samples of chains and use the 2.5th and 97.5th percentiles. The largest split-$\widehat R$ for the two tags across the 27 cells was 1.008. The long and short batch estimates both separated every chain with full coverage from every single-site control chain at the same tag, and from every missed-tile control chain at the omitted tag. Figure~3(b) of the Letter uses the longer batch width at each $K$ on the $1024^2$ lattice. At $K=2.4$, the spin on the second even tile had $\widehat\tau=7635$ (5652--9543) under partial coverage and $0.94$ (0.70--1.20) under full coverage.

We count the effective samples per second for one observable as $8n/(t_{\rm meas}\widehat\tau)$ for eight chains with $n$ retained sweeps each. The timed segments synchronize the device and copy the tags to the host. They exclude compilation, burn-in, and checkpoint writes. For a selector run we add the once-per-layout selection time to $t_{\rm meas}$. The chain-bootstrap intervals for throughput condition on the measured wall times.

\begin{figure}[htbp]
\centering\includegraphics[width=.99\linewidth]{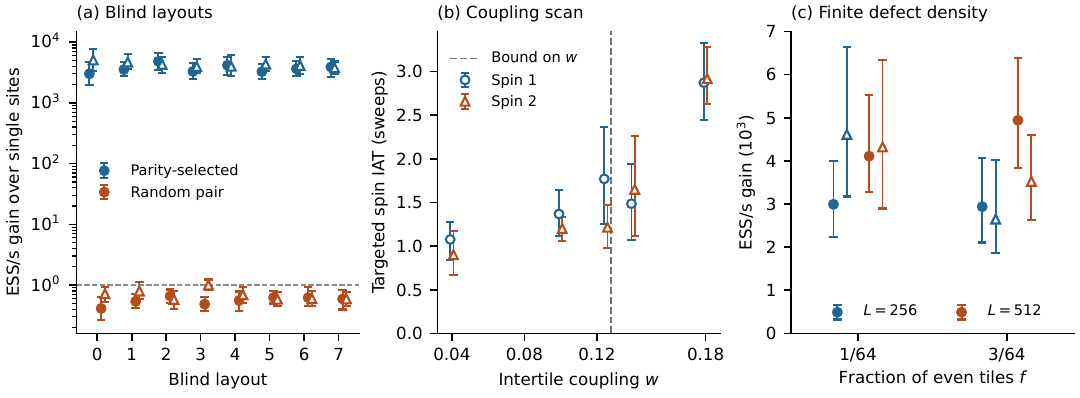}
\caption{\label{fig:gpuchecks}GPU measurements at $K=2.4$. (a) Effective-sample rates relative to single-site updates on all eight blind layouts. Even layout numbers mark adjacent defects, odd numbers pairs at least 64 tile spacings apart. (b) Tagged-spin IAT under full coverage at $L=256$. The dashed line marks the sufficient bound on $w$ in Theorem 1. (c) Effective-sample rates for full coverage relative to single-site updates at $w=0.04$. Circles and triangles denote the two tags. Bars are pointwise 95\% chain-bootstrap intervals with 131\,072-sweep batches. Small horizontal offsets separate overlapping symbols.}
\end{figure}

For the blind test we supplied the signed couplings and the regular tile grid. The selector had to recover both defect coordinates from these inputs. The two defects were adjacent in four layouts and at least 64 tile spacings apart in periodic Manhattan distance in the other four. A uniform selection of two tiles missed both defects in each of the eight layouts. At $L=256$, $K=2.4$, $w=0.04$, the parity-selected update delivered 3012--5084 times the single-site effective-sample rate across eight layouts with two tagged spins each. Figure~\ref{fig:gpuchecks}(a) shows both tags for each layout, including the random-pair control.

For one blind layout at $L=256$, $K=2.4$, $w=0.04$, we continued the single-site and parity-selected chains for 65\,536 sweeps each, recording the energy and both tagged spins after every sweep. Figure~3(a) of the Letter uses the eight single-site trajectories. We average overlapping time pairs within each chain at every integer lag through eight and at the indicated lags through 1024. For individual spins we use the equilibrium mean zero and variance one. For the energy and the product of the two simultaneous spin readings, we subtract each observable's own time average and divide its autocovariance by its variance within that chain. We report the mean correlation across chains with pointwise 95\% Student intervals. At lag 16 the energy gave $0.0012$ ($-0.0021$ to $0.0046$). At lag 1024 the first tagged spin gave $0.755$ ($0.694$ to $0.816$), the spin product $0.512$ ($0.467$ to $0.557$), and the energy $0.0007$ ($-0.0037$ to $0.0050$).

On the $L=512$ array at the same $K$ and $w$, the two-spin product had IAT estimates of 3902 under single-site updates, 1.05 with full coverage, and 1.00 with one missed tile (131\,072-sweep batches). The spin on the missed tile still had an estimated IAT of 6761.

\textit{Density, intertile couplings, and fields.---}
At $K=2.4$ and $w=0.04$ we varied the even-tile fraction on $256^2$ and $512^2$ arrays. We chose tiles uniformly without replacement and made each one even by reversing one bond. Reversing a negative bond on half the tiles and a positive bond on the rest kept the bond histogram fixed. At $L=512$ the two-color block update covered 1024 tiles for $f=1/64$ and 3072 for $f=3/64$. At the lower density a sweep took 48\% longer than a single-site sweep, and the effective-sample rates at the two tags rose by factors of 4108 and 4320. At the higher density the corresponding gains were 4940 and 3525, and each sweep took 73\% longer.

For the adjacent pair at $L=256$, $K=2.4$, we tested uniform external couplings $w=0.10,0.125,0.14,0.18$. The sufficient condition of the theorem is $w<\tfrac12\operatorname{arctanh}(1/4)\simeq0.1277$. At $w=0.18$, full coverage gave tagged IATs of 2.87 and 2.92 sweeps and throughput gains of 1839 and 2165 over single-site updates.

To test spin-flip symmetry explicitly, we enumerated a $4\times4$ torus at $K=2.4$, $w=0.04$ with three independent patterns $\xi_i$ uniform on $[-1,1]$. For each pattern we set $h_i=h_{\max}\xi_i$ at $h_{\max}=0.1$ and $0.2$, and centered each spin by its Gibbs expectation. At $h_{\max}=0.2$ the two tags across the three patterns gave IATs of 6363--7371 with single-site updates and 1.028--1.043 with both even-tile draws. For a separate sampling check we drew 16\,384 independent equilibrium starts per field pattern and amplitude and compared the spin correlations at lags 1 and 16 with enumeration. The pointwise 95\% binomial intervals derived from the flip counts contained the enumerated values in 47 of 48 comparisons. The exception had zero observed flips at lag one and an enumerated correlation of 0.999455.

\section*{S8. All-tile comparison at fixed layout}
The all-tile sampler visits the $M$ tiles in two colors. Both implementations use tabulated 16-state conditionals, identical exterior bonds, and the same tagged sites. For each layout we timed two all-tile lookups (binary search and linear comparison) and chose the faster median. On the V100 of Sec.~S7 we discarded 8192 sweeps and retained 131\,072 per chain. A separate timing interleaved ten pairs of synchronized 2048-sweep runs.

\begin{table}[htb]
\caption{\label{tab:cost}Targeted and all-tile sweeps at $L=512$, $K=2.4$, and $w=0.04$. T and A denote targeted and all-tile updates. IATs are in sweeps. The last column gives the factor by which targeting reduces four-spin draws per effective tagged sample. Brackets give pointwise 95\% intervals from 20\,000 chain resamples within start type, using 256-sweep batches and holding production times fixed for the rate ratios.}
\begin{ruledtabular}
\begin{tabular}{lccccc}
Even fraction $f$ & Spin & Targeted $\tau_x$ & All-tile $\tau_x$ & ESS/s (T/A) & Block draws/ESS (A/T)\\
\hline
\input{strong-baseline-rows}
\end{tabular}
\end{ruledtabular}
\end{table}

At $r=2$, a pass on eight chains took $66.0\,\mu{\rm s}$ with targeting and $48.1\,\mu{\rm s}$ with all-tile updates. At all three densities both schedules gave tagged IATs close to one, and the all-tile sweep delivered more effective samples per second on the V100 (Table~\ref{tab:cost}).

Enumeration on the $4\times4$ torus gives an independent baseline at $K=2.4$, $w=0.04$. The tagged even spin has IAT 1.0193 under full-tile sampling and 1.0418 under the targeted sweep. We also enumerated a variant that visits tiles in color order, draws each even tile jointly, and visits the four sites of each odd tile individually. Its even-spin IATs are near 1.042 and its odd-spin IATs range from 3.017 to 3.045. The all-tile sweep gives 1.011--1.021 on the same odd sites.

For tagged-spin IATs $\tau_{\rm t}$ (targeted) and $\tau_{\rm a}$ (all tiles), the cost per effective sample is $\tau_{\rm t}(Nc_{\rm s}+rc_{\rm b})$ or $\tau_{\rm a}Mc_{\rm b}$, respectively. Here $c_{\rm s}$ and $c_{\rm b}$ are the additive costs of site and tile draws. The costs coincide at
\begin{equation}
 \frac{c_{\rm b}}{c_{\rm s}}
   =\frac{N\tau_{\rm t}}{M\tau_{\rm a}-r\tau_{\rm t}}
\end{equation}
for a positive denominator. The six estimates in Table~\ref{tab:cost} give break-even ratios of 3.92--4.56.

%% file: strong-baseline-rows.tex
$1/32\,768$ & 1 & 1.04 [1.00, 1.08] & 1.07 [1.02, 1.11] & 0.743 [0.701, 0.789] & 33\,420 \\
$1/32\,768$ & 2 & 1.06 [1.02, 1.10] & 1.06 [1.02, 1.11] & 0.732 [0.692, 0.772] & 32\,938 \\
$1/64$ & 1 & 1.11 [1.09, 1.13] & 1.08 [1.05, 1.11] & 0.593 [0.573, 0.616] & 62.1 \\
$1/64$ & 2 & 1.06 [1.01, 1.10] & 1.03 [0.97, 1.07] & 0.593 [0.553, 0.633] & 62.0 \\
$3/64$ & 1 & 1.06 [1.02, 1.09] & 1.01 [0.98, 1.03] & 0.506 [0.486, 0.529] & 20.3 \\
$3/64$ & 2 & 1.08 [1.05, 1.13] & 1.00 [0.97, 1.03] & 0.491 [0.466, 0.516] & 19.7